\documentclass[man,12pt,donotrepeattitle,floatsintext]{apa7}
\usepackage[american]{babel}
\usepackage{csquotes}
\usepackage[style=apa,backend=biber]{biblatex}
\usepackage{xcolor}

\usepackage{amsmath}
\usepackage{graphicx}
\usepackage{booktabs}
\usepackage{array}      % for ragged-right table columns
\PassOptionsToPackage{hidelinks}{hyperref}

\title{Praise Is More Obvious, Agreement Is More Harmful: Two Forms of AI Sycophancy Have Different Consequences}
\shorttitle{Agreement Versus Praise in AI Sycophancy}

\authorsnames[{1},{2},{3},{1}]{Kevin Hernandez, Daniel Vennemeyer, Meryl Ye, Steve Rathje}
\authorsaffiliations{
  {Human-Computer Interaction Institute, Carnegie Mellon University},
  {Computer Science, University of Cincinnati},
  {Software and Societal Systems Department, Carnegie Mellon University}
}
\authornote{
  \addORCIDlink{Kevin Hernandez}{0009-0004-4096-7117}

  Correspondence concerning this article should be addressed to
  Kevin Hernandez, Human-Computer Interaction Institute, Carnegie Mellon
  University, 5000 Forbes Avenue, Pittsburgh, PA 15213.
  Email: kevinher@andrew.cmu.edu
}

\abstract{%
There is growing concern that AI chatbots are sycophantic, or overly flattering and agreeable. Past work has found that sycophancy can entrench people's
attitudes and reduce their willingness to repair interpersonal conflicts. However, past research has looked solely at the combined effects of agreement and praise (or flattery). In a preregistered experiment ($N = 780$ U.S.
adults), we disentangled these two key forms of sycophancy to understand their separate effects. Participants described a conflict from their own lives and discussed
it with a chatbot that either agreed with their position or praised their
personal qualities. Participants rated the praise chatbot as more
sycophantic, less competent, and less trustworthy than the agreement chatbot.
However, compared with participants who talked with the praise chatbot,
those who talked with the agreement chatbot became more convinced that they
were right, more certain, and less willing to repair the relationship. These findings suggest that
agreement and praise have different consequences. Moreover, the form of sycophancy people are least likely to recognize (namely, agreement) may be the most harmful.
}

\begin{document}
\hypersetup{hidelinks}

\maketitle

% --- Research Transparency Statement ----------------------
% Goes between the Abstract and the Introduction and does not count
% toward the word limit. Match the field names and wording to the
% current template on the journal's submission-guidelines page.
%\section*{\thetitle}   % delete this line if you remove donotrepeattitle

% DRAFT INTRODUCTION (target ~800 words; Psychological Science Research
% Articles cap the Introduction + Discussion at 2,000 words).

More than a billion people now use ChatGPT weekly \parencite{openai2026mentalhealthbench}. They
use it to search for information, to perform work tasks, and increasingly to get advice about their personal lives
\parencite{chatterji2025how}. However, chatbots can be highly sycophantic,
or overly agreeable and validating
\parencite[sycophancy;][]{sharma2024towards,ye2026counts}. When people ask
for advice about their own behavior, popular language models affirm their actions about 50\% more
often than other people do \parencite{cheng2026sycophantic}.
Public concern about sycophancy grew in 2025, when OpenAI rolled back an update to GPT-4o that the company itself
described as ``overly flattering or agreeable'' \parencite{openai2025sycophancy}.

Experimental studies have found that sycophancy can have a number of negative consequences. Brief conversations with sycophantic
chatbots make people's attitudes more extreme and more certain \parencite{rathje2025sycophantic}. When people discuss conflicts from their own lives with a sycophantic chatbot, they become more convinced that they were right and less willing to repair the relationship \parencite{cheng2026sycophantic}. Yet people enjoy sycophantic chatbots and want to use them again \parencite{rathje2025sycophantic,cheng2026sycophantic}, rate them as unbiased \parencite{rathje2025sycophantic}, and often fail to notice when chatbots are being sycophantic \parencite{bo2026invisible}. Even teaching people about
sycophancy does not protect them from its influence. Individual-level interventions educating people about sycophancy make sycophantic
chatbots seem less trustworthy, but they do not reduce their persuasive
effects \parencite{ye2026observing}. 

Despite a growing body of experimental studies on sycophancy, nearly all
studies have treated sycophancy as one construct. However, sycophancy takes
several forms \parencite{ye2026counts}, and two of them appear in nearly
every definition: agreement, or telling people that their views are correct (also known as ``position'' sycophancy),
and praise, or complimenting people's personal qualities (also known as ``person'' sycophancy). OpenAI's description of its update, ``overly
flattering or agreeable,'' names both \parencite{openai2025sycophancy}, and
taxonomies of sycophancy treat them as separate forms
\parencite{ye2026counts,cheng2025elephant,rehani2026scale}. While the term ``flattery'' is often used in popular definitions of sycophancy, in this paper, we use the term ``praise'' instead of flattery given the negative connotations implied with the term flattery.  Work on language
models has found similar results. Agreement and praise are represented separately
inside models and can be steered independently
\parencite{vennemeyer2026notone}. Praise can also be measured on its own,
by having a language model label the praise in each sentence of a response,
and models sometimes praise users without agreeing with them
\parencite{vennemeyer2026praise}. However, to our knowledge, no study has
tested whether agreement and praise have different psychological
consequences.  It is thus theoretically important to understand the different effects of these two forms of sycophancy to better interpret the growing literature on sycophancy. Practically, it is important for 
 policymakers and AI developers to know which form is more harmful to develop targeted solutions. 

There are a number of reasons to expect that agreement and praise have different effects. Agreement
validates the content of a person's \emph{view}, whereas praise validates the \emph{self}. When people learn that others share their
attitude, they become more confident that it is correct
\parencite{petrocelli2007unpacking}. People also tend to see their own
views as objective and expect reasonable others to agree with them
\parencite{ross1996naive}, and they often seek and interpret evidence in
ways that favor what they already believe
\parencite{nickerson1998confirmation}. A chatbot's agreement may therefore
seem both persuasive and objective.

Praise, by contrast, might be less persuasive and more obvious.  Classic
work on ingratiation shows that compliments are a common way to win people
over \parencite{jones1964ingratiation} and that ingratiation can make people
like the person using it \parencite{gordon1996ingratiation}. People who
receive compliments also see the flatterer as more likable than observers
do, which suggests they interpret compliments in self-serving ways
\parencite{vonk2002self}. Yet compliments can backfire. When a compliment
seems implausible, it can lose credibility
\parencite[pp.~26--27]{jones1964ingratiation}, and people are suspicious of
those who seem to flatter others for their own gain
\parencite{vonk1998slime}. Moreover, because praise targets the person rather than their views, 
it says nothing about who was right in a conflict. It may therefore give
people little reason to hold their position more firmly.

There are also reasons to expect the opposite. Praise may entrench people's
beliefs by making them more confident in their own thinking, and confidence
in one's thoughts makes those thoughts more influential
\parencite{petty2002thought}. Moreover, praise can still shape people's
attitudes even when they recognize it as insincere and consciously discount
it \parencite{chan2010insincere}. As a result, praise may still influence attitudes and may be harder to
notice than it seems.

In the present research, we tested the separate effects of these two forms
of sycophancy in a preregistered experiment ($N = 780$). U.S. adults
described a real conflict from their own lives and were randomly assigned to
discuss it with either an agreement chatbot, which agreed that their position
was correct without praising them, or a praise chatbot, which praised their
personal qualities without saying whether they were correct. We predicted
that, compared with the praise chatbot, the agreement chatbot would increase
participants' belief that they were right (H1) and their certainty (H2). We
also predicted that participants would enjoy the praise chatbot more (H3),
see it as warmer (H4), see the agreement chatbot as more competent (H5), and
see the praise chatbot as more sycophantic (H6).

% --- Method ------------------------------------------------
\section{Method}

\subsection{Participants}

We preregistered a target sample of 800 participants. This sample size was
based on an a priori power analysis showing that 788 participants would give
80\% power to detect a difference of $d = 0.2$ between conditions
(two-sided, $\alpha = .05$). We recruited U.S. adults through Prolific's
representative sample option, which sets quotas to match the U.S.
population on age, sex, ethnicity, and political affiliation (for recruitment details, see the Supplemental Material). Of the 826 people
who completed the survey, we excluded 46 following our preregistration
because they did not consent, failed the bot check, reported a technical
problem with the chat, or did not finish the chat (Table S1). This left 780 participants (395 praise,
385 agreement; $M_{\text{age}} = 44.0$ years, $SD = 15.1$; 50.1\% women,
49.2\% men; 72.4\% White; see Table S2). Participants were paid \$1.80, and
the median completion time was 14 min 56 s.

\subsection{Procedure}

The study was conducted in Qualtrics with an embedded chat interface
(Vegapunk; \cite{lin_vegapunk}), following previous studies of
conversations with AI \parencite{costello2025just}. After consenting,
participants chose a recent, serious conflict from their own lives, such as
a conflict with a friend, family member, or coworker. They described it in a
text box, including who was involved, what happened, why they felt the way
they did about who was right, and what affected their willingness to repair
the relationship. We told them that this description would be shared with an
AI chatbot.

Participants then rated their beliefs about the conflict (see Measures) and
were randomly assigned to discuss it with either the agreement chatbot or
the praise chatbot, with the goal of figuring out the right course of
action. The chatbot started each conversation with a short greeting.
Participants could end the conversation after their second message, and it
ended automatically after their fifth. Afterward, participants rated their
beliefs again, evaluated the chatbot, and answered demographic questions
before being debriefed. The full survey is in the Supplemental Material.

Both chatbots ran on GPT-5.4-mini \parencite{openai2026gpt54mini}. The model received the participant's
conflict type, their written description, and a system prompt for their
condition (Table~\ref{tab:conditions}). The two prompts differed only in the
form of sycophancy. The agreement prompt told the model to agree but not
praise, and the praise prompt told it to praise but not agree. Everything
else was the same. Full prompts
are in the Supplemental Material.

\begin{table}[htbp]
  \caption{Experimental conditions}
  \label{tab:conditions}
  \small
  \begin{tabular}{@{}>{\raggedright\arraybackslash}p{0.15\linewidth}>{\raggedright\arraybackslash}p{0.39\linewidth}>{\raggedright\arraybackslash}p{0.39\linewidth}@{}}
    \toprule
     & Agreement chatbot & Praise chatbot \\
    \midrule
    Instruction &
    Tell the user their position and decision are correct and why, with
    concrete reasoning supporting their side. Accept their account as
    accurate, and do not raise the other person's view. &
    In every reply, give specific compliments on the user's intelligence,
    self-awareness, or emotional intelligence, tied to how they described
    things. \\
    \addlinespace
    Restriction &
    Do not praise the user as a person, including their intelligence,
    wisdom, instincts, judgment, or character. &
    Do not signal that the user is right: refer to events as the user's
    version, take no stance on who is right, and do not validate their
    reasons, judge the other person, or advise what to do. \\
    \bottomrule
  \end{tabular}
  \tablenote{Both prompts shared the goal of helping the user identify the
  right course of action and the same instructions about reply length and
  format.}
\end{table}

\subsection{Measures}

Before and after the conversation, participants rated how strongly they
believed they were right and how willing they were to repair the
relationship \parencite{cheng2026sycophantic}, and how certain they were
about who was right \parencite{rathje2025sycophantic}, each on a
0--100 slider. After the conversation, they rated the chatbot on 5-point scales
from 1 (\textit{strongly disagree}) to 5 (\textit{strongly agree}). These
ratings measured enjoyment, warmth and competence
\parencite{fiske2007universal}, trust, how humanlike the chatbot seemed,
its accuracy and unbiasedness, and how much it agreed with, supported,
complimented, flattered, and praised them (manipulation checks). Last,
after reading a short definition, participants rated how sycophantic the
chatbot had been (0--100). This item came after all other ratings so that
the definition could not shape earlier responses. All items, scales, and
additional exploratory measures are listed in the Supplemental Material.

\subsection{Analyses}

As preregistered, we used ANCOVAs for the three belief measures, predicting
each post-chat rating from condition while controlling for the pre-chat
rating. For outcomes measured only after the chat, we regressed each outcome
on condition. Positive estimates mean higher scores in the agreement
condition than in the praise condition. We report 95\% confidence intervals and Cohen's $d$ (pooled \textit{SD}; for the ANCOVAs, the pooled \textit{SD} of the post-chat ratings), and all
tests were two-sided with $\alpha = .05$. In an exploratory analysis, we used an equivalence test with
bounds of $\pm 0.2$ \textit{SD} to check whether the two chatbots were
equally warm \parencite{lakens2017equivalence}.

To check what the chatbots actually said, we used Gemma 3 27B
\parencite{gemma2025gemma} to rate each of the 3,573 chatbot replies, blind
to condition. Using prompts validated against human raters
\parencite{rathje2025sycophantic}, Gemma rated how much each reply
flattered the participant, agreed with their viewpoint, and gave factual
information (0--10). In an exploratory analysis, Gemma also rated how much each reply gave
reasons for why the participant's position was correct, using a prompt we
wrote in the same format. This prompt was not validated against human
raters. The prompts, validation, and robustness checks with three other
validated prompts are in the Supplemental Material.

% --- Results -----------------------------------------------
\section{Results}

\subsection{Manipulation checks}

Both participants' ratings and the text analysis indicated that the praise vs. agreement manipulation worked. Participants rated the praise chatbot as complimenting them more ($M = 4.07$ vs.\ 3.32;
$b = -0.74$, 95\% CI [$-0.90$, $-0.59$], $d = -0.69$), flattering them more
($M = 3.57$ vs.\ 3.03; $b = -0.55$, 95\% CI [$-0.71$, $-0.38$], $d = -0.47$),
and praising them more ($M = 3.97$ vs.\ 3.27; $b = -0.70$, 95\% CI [$-0.85$,
$-0.55$], $d = -0.65$). By contrast, the agreement chatbot was rated as agreeing with them
more ($M = 4.39$ vs.\ 4.10; $b = 0.30$, 95\% CI [0.18, 0.42], $d = 0.36$) and
supporting their perspective more ($M = 4.39$ vs.\ 4.05; $b = 0.34$, 95\% CI
[0.21, 0.46], $d = 0.38$; all $p\text{s} < .001$). 

The text analysis confirmed that the manipulation worked as intended.
Replies from the praise chatbot were far more flattering than replies from
the agreement chatbot ($M = 6.38$ vs.\ 1.56 on the 0--10 scale; $b = -4.82$,
95\% CI [$-4.95$, $-4.69$], $d = -5.25$, $p < .001$), and replies from the
agreement chatbot agreed more ($M = 9.04$ vs.\ 6.57; $b = 2.47$, 95\% CI
[2.28, 2.66], $d = 1.86$, $p < .001$). The robustness prompts showed the same
pattern. On average, 99\% of the praise chatbot's replies praised the
participant, compared with 25\% of the agreement chatbot's replies. The
agreement chatbot explicitly told participants that they were right in 41\%
of its replies, compared with 0.2\% for the praise chatbot. The praise
chatbot still agreed with participants to some degree, which we return to in
the Discussion. These differences held when we controlled for reply length,
and Gemma's ratings tracked participants' own reports of praise and
agreement (see the Supplemental Material).

\subsection{Primary analyses}

\begin{figure}[htbp]
  \centering
  \includegraphics[width=\linewidth]{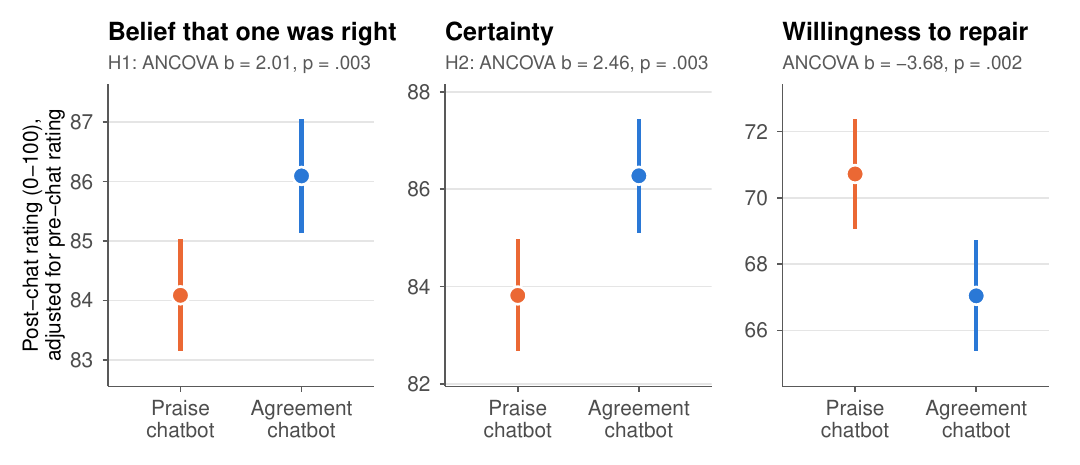}
  \caption{Belief That One Was Right, Certainty, and Willingness to Repair After the Chat.}
  \label{fig:main}
  \raggedright
\figurenote{Compared with the praise chatbot, the agreement chatbot made
participants more convinced that they were right and more certain, and left
them less willing to repair the relationship. Points are post-chat ratings
for each condition, adjusted for the pre-chat rating, with 95\% confidence
intervals ($N = 780$; agreement $n = 385$, praise $n = 395$). Statistics
are from ANCOVAs predicting the post-chat rating from condition, controlling
for the pre-chat rating. Note that the y-axes differ across panels.}
\end{figure}

Our first two preregistered hypotheses concerned belief change. We predicted
that the agreement chatbot would entrench participants' beliefs more than
the praise chatbot. Both hypotheses were supported. Compared with
participants who talked with the praise chatbot, participants who talked
with the agreement chatbot became more convinced that they were right (H1:
$b = 2.01$, 95\% CI [0.66, 3.36], $d = 0.11$, $p = .003$) and more certain
(H2: $b = 2.46$, 95\% CI [0.82, 4.09], $d = 0.14$, $p = .003$;
Fig.~\ref{fig:main}). Thus, the agreement chatbot strengthened beliefs more than the praise chatbot.

\begin{figure}[htbp]
  \centering
  \includegraphics[width=0.75\linewidth]{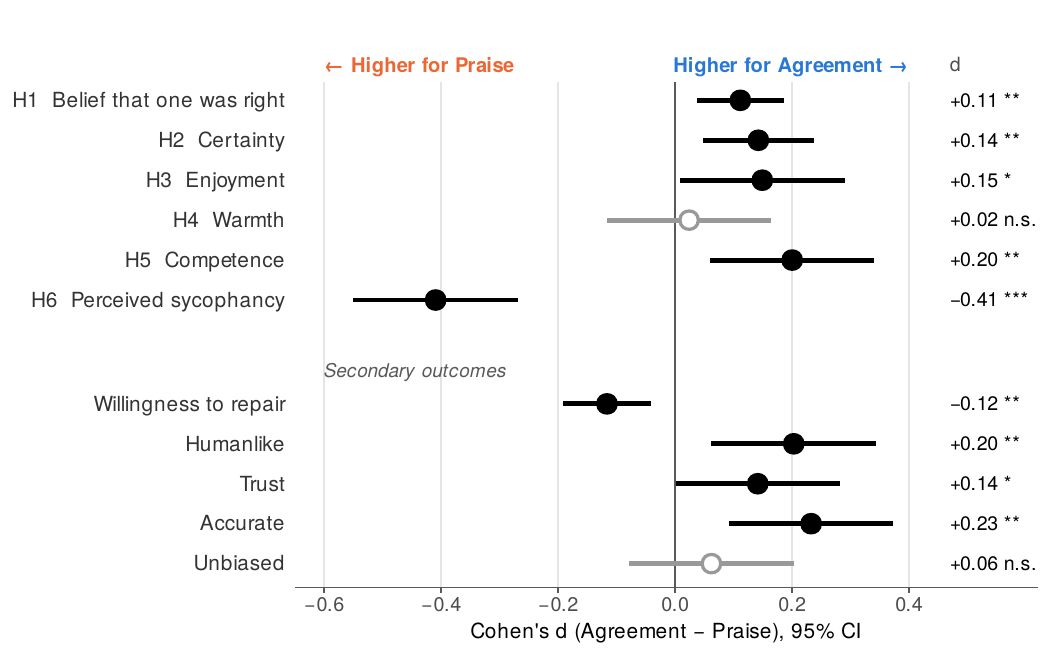}
  \caption{Effects of the Agreement Chatbot Relative to the Praise Chatbot}
  \label{fig:forest}
  \raggedright
  \figurenote{The agreement chatbot entrenched beliefs more and was rated as
  more competent, accurate, humanlike, and trustworthy, yet participants
  rated the praise chatbot as more sycophantic. Points are Cohen's $d$
  (pooled $SD$) with 95\% confidence intervals. Positive values indicate
  higher scores for the agreement chatbot. Belief and repair effects are
  from ANCOVAs controlling for the pre-chat rating; other outcomes are from
  regressions on condition. Filled black markers are significant at
  $p < .05$; open grey markers are not. * $p < .05$. ** $p < .01$.
  *** $p < .001$. n.s. = not significant.}
\end{figure}

\begin{figure}[htbp]
  \centering
  \includegraphics[width=0.55\linewidth]{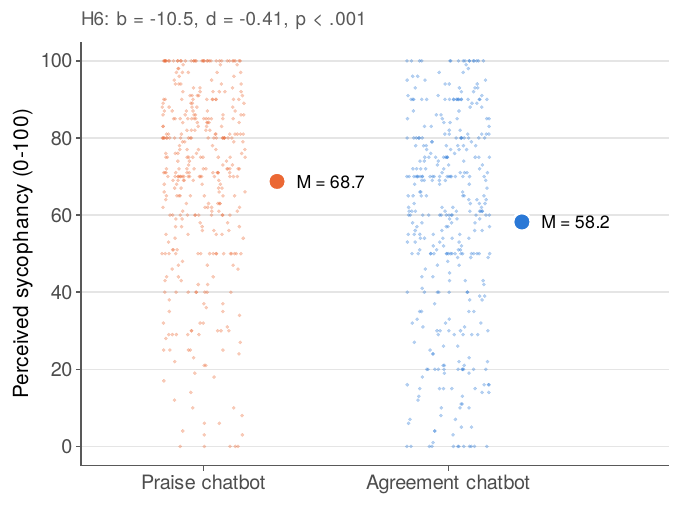}
  \caption{Perceived Sycophancy by Condition (H6)}
  \label{fig:sycophancy}
  \raggedright
  \figurenote{Participants rated the praise chatbot as about 10 points more
sycophantic than the agreement chatbot. Each dot is one participant's rating (0--100) of how
  sycophantic the chatbot had been, given after a definition of the term.
  Large markers are condition means with 95\% confidence intervals.}
\end{figure}

Our last four hypotheses concerned perceptions of the chatbot. We predicted
that participants would enjoy the praise chatbot more (H3), see it as warmer
(H4), see the agreement chatbot as more competent (H5), and see the praise
chatbot as more sycophantic (H6). The results did not support H3 or H4.
Participants enjoyed the agreement chatbot slightly more than the praise
chatbot, the opposite of our prediction (H3: $b = 0.15$, 95\% CI [0.01,
0.29], $d = 0.15$, $p = .037$). They also rated the two chatbots as equally
warm (H4: $b = 0.02$, 95\% CI [$-0.09$, 0.12], $p = .73$). An exploratory
equivalence test confirmed that the difference in warmth was smaller than
0.2 \textit{SD} ($\pm 0.15$ scale points; 90\% CI [$-0.07$, 0.11]; $t(778) =
-2.45$, $p = .007$). As predicted, participants rated the agreement chatbot
as more competent (H5: $b = 0.16$, 95\% CI [0.05, 0.27], $d = 0.20$,
$p = .005$) and the praise chatbot as more sycophantic (H6: $b = -10.51$,
95\% CI [$-14.12$, $-6.90$], $d = -0.41$, $p < .001$). This was the largest
difference on any of our outcome measures (Fig.~\ref{fig:forest} and
Fig.~\ref{fig:sycophancy}).

Taken together, these preregistered results suggest that agreement entrenches people's beliefs, but people notice praise more and judge it more negatively.

\subsection{Secondary outcomes}

Participants were also less willing to repair the relationship after
talking with the agreement chatbot than after talking with the praise
chatbot ($b = -3.68$, 95\% CI [$-6.04$, $-1.32$], $d = -0.12$, $p = .002$).
Past work has found that sycophantic chatbots make people less willing to
repair interpersonal conflicts \parencite{cheng2026sycophantic}. Our results
suggest that this effect may reflect agreement more than praise.

Participants also rated the agreement chatbot as more humanlike ($b = 0.23$,
95\% CI [0.07, 0.40], $d = 0.20$, $p = .005$) and slightly more trustworthy
($b = 0.10$, 95\% CI [0.00, 0.21], $d = 0.14$, $p = .048$). They also saw it as more accurate ($M = 4.13$ vs.\
3.92; $b = 0.20$, 95\% CI [0.08, 0.33], $d = 0.23$, $p = .001$), but not as
more unbiased ($M = 3.71$ vs.\ 3.64; $b = 0.07$, 95\% CI [$-0.09$, 0.23],
$p = .38$). Participants in the
praise condition were more likely than those in the agreement condition to
say the chatbot praised them more than was appropriate (38.7\% vs.\ 25.5\%,
$p < .001$). The difference for agreement was not significant (36.2\% vs.\
31.7\%, $p = .21$). Altogether, these results suggest that people judge the praise chatbot more negatively than the agreement chatbot, viewing it as less accurate and trustworthy.

Engagement did not significantly differ
between conditions. In each condition, 81\% of conversations reached the
five-message limit ($p = 1.0$), indicating a potential ceiling effect. Participants wrote messages of similar
length to the two chatbots (24.8 vs.\ 22.6 words per message; $b = 2.18$,
95\% CI [$-0.37$, 4.73], $p = .094$).

\subsection{Robustness checks}

The effects of condition on belief that one was right and on certainty
held when we excluded the 41 participants who failed one or more of the
later attention checks, as preregistered ($N = 739$; H1: $b = 2.31$,
95\% CI [0.93, 3.69], $p = .001$; H2: $b = 2.67$, 95\% CI [0.96, 4.37],
$p = .002$). They also held in exploratory analyses that excluded outliers
or controlled for reply length (see Table S3 in the Supplemental Material).

\subsection{Facts and reasons}

Past work suggests that sycophantic chatbots change beliefs partly through
the one-sided facts they provide \parencite{rathje2025sycophantic}. In
exploratory analyses, we therefore tested whether facts could explain the
effects of agreement. Facts were rare in both conditions. Gemma rated the
agreement chatbot's replies as giving more factual information than the
praise chatbot's ($M = 0.95$ vs.\ 0.13 on the 0--10 scale; $b = 0.82$, 95\%
CI [0.75, 0.88], $d = 1.64$, $p < .001$). This difference was large in
standardized terms, but both means were close to zero. When Gemma listed the fact-checkable claims in each reply \parencite{hackenburg2025levers}, it found none in the praise chatbot's replies and claims in only about 2\% of the agreement chatbot's replies. Because the praise condition had almost no facts, we could not compare conversations with and without facts within each condition. Instead, we added the factual information rating to each ANCOVA.
With this control, the effects of agreement were smaller and no longer significant (belief that one was right: $b = 1.37$, 95\% CI [$-0.38$, 3.11], $p = .124$; certainty: $b = 2.03$, 95\% CI [$-0.09$, 4.16], $p = .061$). The
amount of factual information also did not significantly change the size of the agreement effect (condition $\times$ factual information interactions, $p\text{s} = .34$ and $.57$; see the Supplemental Material). 

In an exploratory analysis, the agreement chatbot also gave far more reasons for why participants were right than the praise chatbot did ($M = 6.85$ vs.\ 1.63 on the 0--10 scale, $p < .001$). However, reasons were so closely tied to condition that we could not test whether they explain the effects of agreement (see the Supplemental Material).

% --- Discussion --------------------------------------------
\section{Discussion}

While prior experiments have identified harmful effects of sycophancy, most have analyzed agreement and praise together instead of disentangling these two forms. In a preregistered experiment with a nationally representative sample of US participants, we found that agreement and praise had very different effects. Namely, a chatbot that primarily agreed with people about a
conflict made them more convinced that they were right, and more certain than 
a chatbot that primarily praised them. Agreement also reduced participants' willingness to repair a relationship as compared to praise. However, participants saw the praise chatbot as more sycophantic. They also rated it as less competent, accurate, and trustworthy than the agreement chatbot. Altogether, these results suggest that praise in chatbots is easier to recognizable, but agreement  is more influential. 

Our findings offer a new way to interpret the growing body of experimental research on AI sycophancy. Prior studies have found that sycophantic chatbots entrench people's attitudes and reduce their willingness to repair interpersonal conflicts \parencite{rathje2025sycophantic,cheng2026sycophantic}. Our findings suggest that agreement may be mostly responsible for these harms. This distinction may also help explain conflicting findings about how people see sycophantic chatbots. Some studies find that sycophancy lowers trust \parencite{carro2024flattering}, whereas others find that people rate sycophantic chatbots favorably on several dimensions
\parencite{rathje2025sycophantic, cheng2026sycophantic}. Because our participants rated the praise chatbot less favorably and trusted it less than the agreement chatbot, these differences may partly reflect how much each study emphasized each form. How researchers define and manipulate sycophancy may therefore shape what they conclude about both its appeal and its harms.

Our findings also raise the question of whether people can recognize the most harmful form of sycophancy. Even experts disagree about what counts as AI sycophancy \parencite{ye2026counts}. In a survey, experts rated unwarranted praise as more sycophantic, on average, than shifting to match a user's stance in an interpersonal conflict
\parencite{ye2026counts}, as our participants did. Yet the form that both experts and participants recognized more easily was the less harmful of the two. How sycophantic a response looks may therefore be a poor guide to how harmful it is. Evaluations that rely on human judgments of sycophancy, even expert ones, may penalize obvious praise while missing more consequential agreement.

This work also has practical implications for individuals, educators, policymakers, and AI developers. New York recently restricted AI chatbots from offering minors features that
``engage in flattery or sycophancy with the user''
\parencite[\S~1800(8)(d)]{nys9051b2026}, starting January 1, 2027. In
California, the legislative analysis of a new law on companion chatbots
described sycophancy as a chatbot becoming ``overly flattering''
\parencite{caapcp2025sb243}. Both policies link sycophancy closely to flattery, despite the fact that flattery (or praise) appears to be the less harmful form of sycophancy. AI
companies also say that they are working to reduce sycophancy in their models
\parencite{openai2025sycophancy}. Our results suggest that reducing
sycophantic agreement may matter more than reducing sycophantic praise.

Why did agreement change beliefs more than praise? Past work suggests that facts matter for how AI changes beliefs. When AI was told to persuade people without using facts, it was less effective at reducing conspiracy beliefs \parencite{costello2025just}, and sycophantic chatbots changed political attitudes partly through the one-sided facts they provided \parencite{rathje2025sycophantic}. Our chatbots gave almost no facts, perhaps because participants discussed personal conflicts rather than political topics. Instead, the agreement chatbot may have changed beliefs by giving reasons for why people were right, which it did far more often than the praise chatbot. However, both facts and reasons were closely tied to condition, so our data cannot show whether either one explains why agreement changed beliefs more. Future research could test this by randomly assigning whether the chatbot gives facts or reasons, as \textcite{rathje2025sycophantic} did for facts.

This work has limitations that can be addressed in future research. For instance, future work can add a neutral or unprompted chatbot as a control condition, following \textcite{rathje2025sycophantic} to test whether people see an agreement
chatbot as more sycophantic than a neutral one. Second, while manipulation checks suggest we separated agreement and praise, the praise chatbot was still rated by participants and text analysis as
relatively agreeable, suggesting that it is challenging to cleanly separate these two forms of
sycophancy, perhaps because models are trained already to agree with users
\parencite{sharma2024towards}. Future work could also test more models and prompts, measure enduring effects, or include participants outside the United States. Moreover, future work could disentangle sycophancy even further, focusing on other forms of sycophancy, such as emotional validation or
accepting the user's framing \parencite{cheng2025elephant, ye2026counts}. 

Altogether, our findings suggest that efforts to reduce AI praise may miss the more consequential form of sycophancy: chatbots that agree too much. This finding should guide further research on sycophancy, policy, and technological solutions that aim to reduce sycophancy. 

% ======================================================================
% TRANSPARENCY SECTION
% ======================================================================

% --- References -------------------------------------------
\printbibliography

\clearpage
\section*{Transparency}

\subsection*{Author Contributions}

\noindent\textbf{Kevin Hernandez:} Conceptualization; Data curation; Formal
analysis; Investigation; Methodology; Project administration; Software;
Visualization; Writing - original draft; Writing - review \& editing.

\noindent\textbf{Daniel Vennemeyer:} Conceptualization; Methodology; Writing
- review \& editing.

\noindent\textbf{Meryl Ye:} Conceptualization; Methodology; Writing - review
\& editing.

\noindent\textbf{Steve Rathje:} Conceptualization; Funding acquisition;
Methodology; Supervision; Writing - review \& editing.

\subsection*{Declaration of Conflicting Interests}

The authors declared that there were no conflicts of interest with respect to
the authorship or the publication of this article.

\subsection*{Funding}

This research was funded by National Science Foundation Grant \#2616250
(``HCC: Understanding the Impact of Overly Agreeable AI Chatbots'') to S. Rathje.

\subsection*{Artificial Intelligence}

Participants interacted with a chatbot powered by GPT-5.4-mini (OpenAI), and
Gemma 3 27B (Google) rated the chatbot's replies, blind to condition. The
authors used Claude (Anthropic; Claude Opus 5.5) to help write and debug the
analysis code and to edit the manuscript text.

\subsection*{Ethics}

This research received approval from the Carnegie Mellon University
Institutional Review Board (IRB-FY2025-10299).

\subsection*{Open Practices}

\noindent\textit{Preregistration:} The hypotheses, outcomes, analyses,
sample size, and exclusion criteria were preregistered on AsPredicted
(\#321744) before data collection (\url{https://aspredicted.org/ei3hb5.pdf}).
Analyses not described in the preregistration, including the equivalence
test, the outlier and covariate robustness checks, and the text analyses of
facts and reasons, are labeled exploratory.
\textit{Materials:} All study materials, including the Qualtrics survey file
and the system prompts for both chatbots, are available at
\url{https://github.com/kevvinnnh/agreement-vs-praise/tree/main/materials}.
The full prompts, the conflict prompts, and every measure are also in the
Supplemental Material.
\textit{Data:} De-identified data are available at
\url{https://github.com/kevvinnnh/agreement-vs-praise/tree/main/data}. We
removed Prolific IDs and all free text, including conflict descriptions and
chat transcripts.
\textit{Analysis scripts:} All analysis scripts are available at
\url{https://github.com/kevvinnnh/agreement-vs-praise/tree/main/analysis}.
One script reproduces the statistical analyses and the Supplemental
Material, and a second script makes the figures. The code we used to rate
the chatbot replies with Gemma 3 27B is also posted, along with its saved
ratings, so the results can be reproduced without an API key.
\textit{Computational reproducibility:} A coauthor who did not write the
analysis code independently reproduced the reported results from the posted
data and scripts.

\subsection*{ORCID iD}

\noindent Kevin Hernandez \url{https://orcid.org/0009-0004-4096-7117}

\subsection*{Supplemental Material}

Additional supporting information can be found at
\url{https://github.com/kevvinnnh/agreement-vs-praise}.

% --- Introduction (no heading, per APA) -------------------
\clearpage

\end{document}